\documentclass[11pt]{article}

\usepackage[T1]{fontenc}
\usepackage[utf8]{inputenc}
\usepackage{lmodern}
\usepackage{microtype}
\usepackage{amsmath,amssymb,amsthm,mathtools}
\usepackage{booktabs}
\usepackage{enumitem}
\usepackage{csquotes}
\usepackage{xcolor}
\usepackage[numbers,square]{natbib}
\usepackage{xurl}
\usepackage[hidelinks]{hyperref}
\newcommand{\doi}[1]{\href{https://doi.org/#1}{doi:\nolinkurl{#1}}}
\usepackage[nameinlink,capitalise]{cleveref}
\usepackage[a4paper,margin=32mm]{geometry}

\newtheorem{theorem}{Theorem}[section]
\newtheorem{proposition}[theorem]{Proposition}

\theoremstyle{definition}

\theoremstyle{remark}

\newcommand{\step}{\mathrel{\longrightarrow}}
\newcommand{\steps}{\mathrel{\longrightarrow^{*}}}
\newcommand{\enc}[1]{\langle #1\rangle}

\title{Undecidability Beyond the Turing Machine:\\
Finite Means, Infinite Evolution, and Observation}
\author{Vesa Halava\\
\small Department of Mathematics and Statistics\\
\small University of Turku, Finland\\
\small\texttt{vesa.halava@utu.fi}}
\date{}

\begin{document}

\maketitle

\begin{abstract}
A finite computation can witness an achievement. What can it tell us about the whole course of a process? We compare three ways of proving undecidability: diagonalization, reduction, and direct proof in the sense of Markov. We concentrate on the first and third because a reduction carries the obstruction from one problem to another. Markov's normal algorithms bring the question into focus even for a Boolean function given by its complete truth table. We adapt his argument to $N$-simple numbers. We close by returning to halting: a test for nonhalting would let us
find the longest halting run among all machines of a given size and
construct a machine of that size that runs longer and still halts.
\end{abstract}

\section{Introduction}
\label{sec:introduction}

A Turing machine halts, a word appears in a derivation, or a tuple of
integers solves an equation. In each case a finite object can settle the
question before us. The difficulty begins when we ask whether such an
object will ever be found. Turing machines, semi-Thue systems, partial
recursive functions, and Diophantine equations give that question quite
different mathematical forms. This raises the question pursued here:
\begin{quote}
What remains invariant when undecidability passes from one computational
formalism to another?
\end{quote}

The usual pedagogical account begins with Turing machines, proves the
undecidability of the halting problem by diagonalization, and transfers
the result to other formalisms by reduction. We distinguish three ways
of organizing an undecidability proof. In a diagonal argument a proposed
uniform procedure is confronted with a computation constructed to
disagree with its prediction. A reduction translates instances of a
known undecidable problem into instances of the problem under study.
In a direct proof of the kind given by Markov, the ability to decide the
proposed property supplies the means to construct a counterexample to
the decision itself. These descriptions concern the work done by each
argument and can overlap. Our emphasis falls on diagonalization and
Markov's direct proof. A reduction carries the distinction at issue
through its translation, and the mathematical reason for the distinction
may remain most visible on the source side.

We begin with halting because the role of finitude is already clear
there. A terminating computation supplies its own finite witness. A
computation still running leaves open what the next step may bring.
Particular machines may admit finite proofs that they will run forever.
Diagonalization establishes the obstruction to a uniform decision: a
machine has a finite description, a universal machine can interpret
that description, and a description can be supplied as input to the
very procedure that purports to decide its behaviour.

What counts as an achievement depends on the question asked of the
formalism. Turing's original question about a circle-free machine asks
whether it continues to print output figures without bound. Observing
one more figure settles one more finite demand. In a semi-Thue system
we must also specify whether a designated word is to occur on some
branch or a condition is to hold on every branch. In Hilbert's tenth
problem the observation takes the form of checking a proposed solution
by substitution. The observer here is external to the process being
interpreted. The checking procedure may itself be entirely effective.

Markov's example starts with an object we can already inspect in full:
the truth table of a Boolean function. The question concerns the length
of a normal algorithm computing it. If we could recognize tables requiring
long schemes, a single fixed scheme could select such a table at each
arity and compute its function on every input of that length
\cite{Markov1964,Markov1967,Matiyasevich1984}. We follow this argument
through to its contradiction and adapt it to $N$-simple numbers. For each
fixed state bound $N$, the qualifying halting outputs form a finite set.
The question is whether membership can be decided uniformly as $N$ varies.

The final example returns to the halting problem with which we began.
An observer can run all machines of a given size side by side and
record each one that halts. A test for nonhalting would tell the
observer which machines may be set aside. The remaining computations
could then be run to completion and their longest running time found.
We use Markov's idea to construct a machine within the same state
bound that exceeds this time and halts. This gives a second view of
the diagonal argument: in Section~\ref{sec:turing} the machine receives
its own description; in Section~\ref{sec:direct-nonhalting} it belongs
to the finite class whose halting runs it is constructed to outlast.

The distinction between observing a computation through any given
finite stage and making an assertion about all stages also connects
our discussion with Almog's account of genuine finitude in first-order
arithmetic \cite{Almog2026}.

\section{Turing Machines and the Halting Problem}
\label{sec:turing}

\subsection{Turing machines}

A Turing machine has a tape divided into squares, a finite alphabet,
finitely many internal states, and a head scanning one square at a time.
A finite transition table determines, from the current state and scanned
symbol, what symbol to write, how to move the head, and which state to
enter. The computation halts upon reaching a designated halting state
or a configuration with no applicable instruction.

A \emph{configuration} records the current state, tape contents, and
head position. Starting from a finite input $x$ on an otherwise blank
tape, a machine $M$ generates a finite or infinite sequence
\[
c_0,c_1,c_2,\ldots .
\]
Each configuration reached after finitely many steps has a finite
description. The transition table is also finite, but there is no
uniform computable bound, in terms of the machine and input, on the
length of terminating computations.

We write $M(x)\downarrow$ if the computation halts and $M(x)\uparrow$
otherwise. A finite computation ending in a halting configuration
witnesses termination. Continued execution, by itself, establishes only
that the machine has not halted yet; it does not certify that the
computation will continue forever. Particular computations may admit
finite proofs of nonhalting, but there is no uniform effective method
deciding halting for every machine and input.

Halting is determined by the transition rules, whereas the meaning
assigned to the terminal configuration is specified externally.
An input convention determines how $x$ is presented, and an output
convention determines which part of the final tape is read and what
it represents. The machine need not perform a further act of
recognizing its result as an answer to the question being asked.

A machine table is itself a finite symbolic object, so it can be
encoded as a word or number $\langle M\rangle$ and supplied as data
to another machine. A universal Turing machine $U$ interprets an
encoding $\langle M,x\rangle$ and simulates $M$ on $x$. In particular,
\[
M(x)\downarrow
\quad\Longleftrightarrow\quad
U(\langle M,x\rangle)\downarrow .
\]
One fixed finite transition table can thus interpret arbitrarily
many machine descriptions and simulate their potentially unbounded
computations. Since descriptions are themselves admissible inputs,
this representation also permits self-application:
a machine can be given its own description.

\subsection{The halting problem}

The halting problem asks for a machine $H$ that terminates on every
encoded pair $\langle M,x\rangle$ and correctly returns
\[
H(\langle M,x\rangle)=
\begin{cases}
1,&\text{if }M(x)\downarrow,\\
0,&\text{if }M(x)\uparrow.
\end{cases}
\]
Here $0$ and $1$ are outputs interpreted according to a fixed
convention. The requirement that $H$ always terminate is essential:
simulation alone confirms halting whenever it occurs, but supplies
no negative verdict when the simulated computation continues forever.

Suppose that such an $H$ exists. Construct a machine $D$ which, on
input $\langle M\rangle$, runs $H$ on
$\langle M,\langle M\rangle\rangle$. If $H$ returns $1$, then $D$
continues forever; if $H$ returns $0$, then $D$ halts. Thus
\[
D(\langle M\rangle)\downarrow
\quad\Longleftrightarrow\quad
M(\langle M\rangle)\uparrow.
\]
Taking $M=D$ gives
\[
D(\langle D\rangle)\downarrow
\quad\Longleftrightarrow\quad
D(\langle D\rangle)\uparrow,
\]
a contradiction. Hence no such total decision procedure exists.

The construction also illustrates how observation can become part
of another computation: the output convention for $H$ is implemented
in the control of $D$, which responds to the reported verdict.
Formalizing this observation does not remove the obstruction.

For the present argument, diagonalization is the point at which
finite description, potentially unbounded evolution, universal
interpretation, and self-application meet. It shows that these
resources preclude a uniform effective decision of whether an
arbitrary computation is finite or infinite. The finite-witness
asymmetry motivates the question; the diagonal argument establishes
the impossibility.

\subsection{Turing's original finite--infinite distinction}
\label{subsec23}

Turing's original 1936 analysis distinguishes machines that produce
only finitely many output figures, called \emph{circular}, from
machines that produce figures without bound, called \emph{circle-free}
\cite{Turing1936}. A circular machine may stop, or it may operate
forever while producing no further figures. Thus infinite execution
and infinite productive computation are different properties.

Here too an observation convention is present: designated symbols
count as output figures, while other operations belong to the
computation without contributing to its output. If $P(M,n,s)$ means
that by stage $s$ machine $M$ has produced at least $n$ output
figures, then circle-freeness has the form
\begin{equation}\label{eq1}
\forall n\,\exists s\;P(M,n,s).
\end{equation}
Each particular demand has a finite witness when it is met.
However, meeting any finite number of these demands does not by
itself establish that all will be met. The modern halting problem
provides our simplest diagonal argument, while circle-freeness
makes the distinction between finite achievement and unbounded
productivity especially explicit.

The passage from finite stages to a limit also appears in Turing's
1938 doctoral thesis, published as \emph{Systems of Logic Based on
Ordinals} \cite{Turing1939}. Starting from a logical system $L$,
Turing considers successive strengthenings
\[
L,\quad L_1,\quad L_2,\quad\ldots
\]
and a limit system $L_\omega$ whose theorems comprise those
provable at the finite stages. He continues this construction
through constructive ordinals. These are stages of logical
strengthening, not transfinite execution steps of an ordinary
Turing machine.

The connection with undecidability is explicit. In
Section~10 of that work, Turing constructs ordinal expressions
representing $\omega$ if a given machine never prints $0$, and
$0$ otherwise, and uses this construction in an impossibility
argument. The underlying obstruction is Turing's earlier result that no
algorithm decides whether an arbitrary machine ever prints a
specified symbol \cite{Turing1936}; deciding that it never prints
$0$ would decide the complementary question. In Section~11 he distinguishes mechanical formal
operations from the recognition of expressions as valid ordinal
formulae. Finite symbolic representation therefore does not
automatically provide effective recognition of the represented
ordinal structure.

These observations place the present theme within Turing's own
work. Our purpose is to follow how the finite--infinite boundary
changes across other formalisms. Throughout, the variables $n$
and $s$ in \eqref{eq1} range over the standard natural numbers:
each denotes a genuinely finite demand or computation stage.
Section~\ref{subsec33} returns to the difficulty of delimiting
this standard domain within first-order arithmetic.

\section{The Finite--Infinite Boundary}
\label{sec:boundary}

The halting problem exhibits a simple asymmetry.  A terminating computation
eventually supplies a genuinely finite witness of its termination.  An
infinite computation supplies no corresponding finite event certifying that
it will continue forever.  Recursive enumerability gives this distinction a
precise form \cite{Post1944,BoolosBurgessJeffrey2007}.

\subsection{Recursive enumerability and finite witnesses}

A set $A\subseteq\mathbb N$ is \emph{recursively enumerable}
(r.e.) if an effective procedure recognizes its members:
on input $x$, it eventually accepts exactly when $x\in A$.
Equivalently, there is a decidable relation $R$ such that
\[
x\in A
\quad\Longleftrightarrow\quad
\exists t\;R(x,t).
\]
The number $t$ encodes a finite witness whose validity can be
checked effectively. A decidable set requires more: a procedure
must terminate with a correct yes-or-no answer on every input.

For the halting set
\[
K=\{\langle M,x\rangle:M(x)\downarrow\},
\]
let $\operatorname{HaltsBy}(M,x,n)$ mean that $M$ on input $x$
halts within $n$ steps. This predicate is decidable by bounded
simulation, and
\[
M(x)\downarrow
\quad\Longleftrightarrow\quad
\exists n\;\operatorname{HaltsBy}(M,x,n).
\]
Thus $K$ is r.e. The observation required here is effective:
a simulator checks whether a halting configuration has been
reached within the specified finite bound.

Nonhalting has the complementary form
\[
M(x)\uparrow
\quad\Longleftrightarrow\quad
\forall n\;\neg\operatorname{HaltsBy}(M,x,n).
\]
An unsuccessful bounded simulation establishes only that the
machine has not halted within that bound. This does not exclude
finite proofs of nonhalting for particular computations:
for example, a repeated configuration of a deterministic
machine certifies that its subsequent execution will repeat
forever. Such a proof uses a property of the transition rules,
rather than merely the absence of halting so far.

The general limitation is therefore not that nonhalting can
never have a finite proof. It is that no effective system of
finite certificates can characterize all and only the
nonhalting instances. Otherwise $\overline K$ would be r.e.;
running recognizers for $K$ and $\overline K$ in parallel
would decide halting, contrary to Section~\ref{sec:turing}.
Consequently,
\[
K\text{ is r.e.},
\qquad
\overline K\text{ is not r.e.}
\]

Turing's circle-free condition has a further quantifier:
\[
\forall n\,\exists s\;P(M,n,s).
\]
Here each output demand has a finite witness when it is met,
but verifying any finite collection of demands does not
establish that all will be met. Again, particular machines
may admit finite proofs of this global property. The
distinction is between observing finite achievements,
proving properties of particular processes, and possessing
a uniform effective method covering every instance.

\subsection{The genuinely finite in first-order arithmetic}
\label{subsec33}

Almog identifies a closely related boundary in first-order arithmetic
\cite{Almog2026}. Arithmetic can represent numerals, finite sequences,
proofs, and computations. What first-order axioms cannot do is ensure
that the natural-number domain consists exactly of the standard
natural numbers in every model.

A nonstandard model contains elements greater than every standard
numeral. Internally these elements are nevertheless numbers, and
may occur in objects the model regards as finite computations or
finite proofs. Thus first-order arithmetic can represent finite
iteration without excluding its nonstandard extensions.

The predicate $\operatorname{HaltsBy}$ makes the connection
particularly direct. Suppose that $M(x)$ does not halt. In the
standard model,
\[
\varphi_{M,x}
=\forall n\,\neg\operatorname{HaltsBy}(M,x,n)
\]
is true: there is no genuinely finite halting stage.

Let $T$ be a consistent first-order theory extending Peano
arithmetic, with the usual arithmetization of finite computations.
If $T$ does not prove $\varphi_{M,x}$, then
\[
T\cup\{\neg\varphi_{M,x}\}
\]
is consistent and, by the completeness theorem, has a model.
In this model,
\[
\exists n\,\operatorname{HaltsBy}(M,x,n)
\]
holds. For every standard natural number $k$, however, PA verifies
the particular finite computation and proves
\[
\neg\operatorname{HaltsBy}(M,x,\overline{k}),
\]
where $\overline{k}$ is the numeral for $k$. Consequently, the
purported halting stage in the model must be nonstandard.
The model contains what it regards as a finite computation
witnessing halting, although no genuinely finite computation
does so.

This is the same kind of phenomenon that Almog emphasizes in
the case of arithmetized proof \cite{Almog2026}. For a fixed
effective proof system, a nonstandard model may satisfy
\[
\exists n\,\operatorname{Proof}(n,\ulcorner\psi\urcorner)
\]
by means of a nonstandard proof code, although no genuine finite
proof of $\psi$ exists. Each standard candidate can be checked;
the model's existential assertion is instead witnessed outside
the standard numbers.

The distinction between standard and nonstandard witnesses is
made externally, in the metatheory. Internally, the same
arithmetical predicates apply to both. This is another role
for external interpretation: identifying a model's internally
finite objects with genuinely finite computations or proofs
requires attention to whether their codes and lengths are
standard.

The computational and model-theoretic limitations are not the
same theorem. The first concerns effective recognition; the
second concerns first-order models and provability. They
nevertheless meet at a common boundary: access to every
particular genuinely finite stage does not by itself provide
control over the domain of all such stages.

More precisely, first-order axioms true in $\mathbb N$ cannot
exclude all nonstandard models, even if one takes every
first-order sentence true in $\mathbb N$ as an axiom.
This follows from compactness. The limitation is therefore
not an inability to reason about the standard natural numbers,
but an inability to characterize their domain up to isomorphism
by first-order axioms. The next three sections examine how the
computational boundary changes form when the Turing-machine
architecture is removed.

\section{Semi-Thue Systems: Branching Beyond Every Finite Stage}
\label{sec:thue}

\subsection{Rewriting and observation}

A semi-Thue system is a pair $S=(A,R)$, where $A$ is a finite
alphabet and $R\subseteq A^*\times A^*$ is a finite set of rules.
A rule $u\to v$ may be applied within any context:
\[
xuy\step_S xvy
\qquad(x,y\in A^*).
\]
A word is the whole configuration; there is no separate head
or intrinsic control state. Several rules or occurrences may
be available, so a starting word generates a derivation tree
rather than a single computation path. This tree is finitely
branching, since each finite word has only finitely many
immediate successors.

A bare rewriting relation specifies neither input and output
roles nor acceptance. As with Turing machines, these are
supplied externally, but branching makes the observation
convention especially important. For a distinguished verdict
symbol $Y$, existential acceptance means
\[
S\text{ accepts }w
\quad\Longleftrightarrow\quad
\exists z\in A^*\;
\bigl(w\steps_S z\text{ and $Y$ occurs in }z\bigr).
\]
One finite accepting branch suffices; other branches may
terminate without $Y$ or continue forever. Likewise, reaching
a terminal word along one branch differs from termination
of every branch. The computational question therefore
concerns rewriting rules, an input encoding, and a specified
observation protocol.

An effective observation protocol can itself be implemented
by rewriting. Its external specification does not require
leaving the formalism, but its implementation must preserve
the intended quantification over branches.

\subsection{Finite witnesses and unbounded depth}

Reachability has a finite witness:
\[
u=w_0\step_S w_1\step_S\cdots\step_S w_m=v.
\]
Since finite derivations can be enumerated effectively, both
the word-reachability set
\[
\mathrm{WP}
=\{\enc{S,u,v}:u\steps_S v\}
\]
and existential $Y$-acceptance are r.e. Failure to find a
successful derivation in a finite search does not, by itself,
establish that none exists anywhere in the tree.

For infinite derivations, finite branching provides a further
connection. By K\"onig's lemma,
\[
\text{there is an infinite derivation from }w
\quad\Longleftrightarrow\quad
\forall n\,\exists\text{ a derivation from }w
\text{ of length }n.
\]
Every finite depth can be witnessed without any finite
derivation being the completed infinite branch.

This resembles Turing's circle-free condition
$\forall n\,\exists s\;P(M,n,s)$, but the effective structure
differs. For each fixed $n$, finite branching allows us to explore the derivation tree exhaustively to depth \(n\) and decide whether any branch reaches that depth. Thus existence of an infinite
branch is a universal condition over decidable finite tests.
If every branch is finite, finite branching implies that
the whole derivation tree is finite, and exhaustive exploration
eventually verifies this.

An infinite branch may nevertheless coexist with terminal
branches. What counts as success, termination, or infinite
behaviour depends on the observation question.

\subsection{Universality and internal diagonalization}

A fixed universal semi-Thue system $U$ can simulate a system
$S$ from a finite encoding $\varphi(S,w)$ of its rules and
starting word \cite{HalavaMatiyasevichNiskanen2017}.
Finite derivations of $S$ are represented by derivations of
$U$ through encoded configurations. The interpreter and
the processes it interprets therefore belong to the same
formalism: rewriting descriptions become data for rewriting.

This permits self-application and diagonalization within
rewriting itself. For the observation convention above, let
\[
\mathrm{ASSERT}
=\{\enc{S,w}:S\text{ has a finite derivation from }w
\text{ reaching a word containing }Y\}.
\]
ASSERT is r.e., whereas its complement is not r.e.;
the analogous result holds for the complement of the general
word problem. These results are established by internal diagonal constructions,
with the required encoding and observation machinery,
in \cite{HalavaNiskanenDiagonalization}.

The branching semantics must be retained throughout:
a single accepting derivation does not imply agreement
or termination on other branches. Internal diagonalization
therefore requires explicit handling of observation and
control, rather than treating a nondeterministic derivation
tree as one deterministic run.

The semi-Thue example preserves finite description,
universal interpretation, and self-application while
replacing a single computation by a branching space.
The finite--infinite boundary remains, but its precise
form depends on which property of that space is observed.

\section{Partial Recursive Functions: Partiality and Totality}
\label{sec:recursive}

\subsection{Computation without configurations}

Partial recursive functions present computation without an explicit tape
or rewriting graph. Starting from initial functions, one closes under
composition, primitive recursion, and unbounded minimization. To illustrate
the last operation, let $g$ be a total recursive function and put
\[
f(\vec x)=\mu y\,[g(\vec x,y)=0].
\]
Then $f(\vec x)$ is the least $y$ satisfying the displayed condition,
if such a $y$ exists, and is undefined otherwise.

Since $g$ is total, each individual test terminates. Searching through
\[
0,1,2,\ldots
\]
therefore finds the least zero whenever one exists. If no zero exists,
the search continues forever. In the general definition, where $g$
may itself be partial, minimization returns $y$ only when
$g(\vec x,y)=0$ and every earlier value $g(\vec x,z)$, $z<y$,
is defined and nonzero.

This formulation removes the geometry of configurations but preserves
the finite--infinite boundary. Definedness has a finite computational
witness, while a search may remain undefined even though every
individual test terminates: the sequence of unsuccessful tests
has no endpoint.

Observation here concerns the return of a value under the chosen
evaluation procedure. What that value represents is specified
externally. Totality asks a further, global question about all
inputs; it is not an additional output obtained by evaluating
the function on one input.

The partial recursive functions admit an effective enumeration
\[
\varphi_0,\varphi_1,\varphi_2,\ldots
\]
and a universal partial recursive function satisfying
\[
\varphi_u(\enc{e,x})\simeq\varphi_e(x).
\]
The symbol $\simeq$ means equality when defined, with both sides undefined otherwise.
An index $e$ plays the same dual role as a description number $\langle M\rangle$ of a Turing
machine or an encoding of a semi-Thue system.  It is a finite natural number
which can be manipulated as data and interpreted as a potentially unbounded
process.

Self-application is then written simply as $\varphi_e(e)$.  The familiar
undecidability of definedness follows by the same diagonal structure as the
halting problem.

For the thesis of this paper, however, the more revealing property is
\emph{totality}.  Let $T(e,x,s)$ mean that the computation of $\varphi_e(x)$
terminates by stage $s$.  Then
\[
\varphi_e\text{ is total}
\quad\Longleftrightarrow\quad
\forall x\,\exists s\;T(e,x,s).
\]
Compare this with Turing's productive condition
\[
M\text{ is circle-free}
\quad\Longleftrightarrow\quad
\forall n\,\exists s\;P(M,n,s).
\]
In both cases, every individual finite challenge is eventually met.  For
circle-freeness the challenge is to produce the first $n$ output symbols; for
totality it is to terminate on the particular finite input $x$.  But neither
property is certified by completing one final finite challenge.

This analogy is conceptually stronger than the usual comparison between
partial functions and nonhalting computations.  It shows that the same
finite--infinite pattern can govern a global property made entirely of
successful finite computations.

\subsection{Primitive recursion and engineered totality}

The primitive recursive functions provide an instructive contrast.  Every
primitive recursive function is total by construction.  Yet there is no
primitive recursive universal evaluator for all primitive recursive
functions.  If a primitive recursive $U$ satisfied
\[
U(\enc{e,x})=\psi_e(x)
\]
for an enumeration of all unary primitive recursive functions, then
\[
g(x)=U(\enc{x,x})+1
\]
would itself be primitive recursive and hence equal to some $\psi_k$.  But
then
\[
g(k)=U(\enc{k,k})+1=\psi_k(k)+1=g(k)+1,
\]
a contradiction.

There is, of course, an effective evaluator for primitive recursive programs;
it simply lies outside the primitive recursive class.  This distinction is
important.  A class can contain very complicated total functions while excluding the combination of internal universality and closure under the corresponding diagonal construction.

Primitive recursion guarantees termination on each input. What does this
guarantee tell us about the range of a function?
For example, given a machine $M$ and input $x$, the function
\[
f_{M,x}(n)=
\begin{cases}
0,&\text{if $M(x)$ halts within $n$ steps},\\
1,&\text{otherwise}
\end{cases}
\]
is primitive recursive. Nevertheless, deciding whether such a
function ever takes the value $0$ would decide the halting
problem. Every individual evaluation terminates, while the
existence of a successful evaluation still ranges over an
unbounded domain.

\section{Hilbert's Tenth Problem: Finite Witnesses Without Visible Evolution}
\label{sec:h10}

\subsection{A static arithmetic problem}

Hilbert's tenth problem asks for a general method deciding whether a polynomial
equation with integer coefficients has an integer solution.  Given
\[
p(a,x_1,\ldots,x_m)\in\mathbb Z[a,x_1,\ldots,x_m],
\]
one asks whether
\[
\exists x_1,\ldots,x_m\in\mathbb Z\quad
p(a,x_1,\ldots,x_m)=0.
\]

A positive answer has an immediate finite witness: a tuple of integers at
which the polynomial vanishes.  By effectively enumerating integer tuples and
evaluating the polynomial, every existing solution will eventually be found.
The solvability relation is therefore r.e.

Here observation takes the form of checking a proposed solution:
the equation itself performs no computation. The domain of
solutions and the interpretation of the parameter are specified
externally, while substitution provides an effective test of
each candidate witness. An enumeration procedure makes this
search operational, but is distinct from the equation.

A negative answer has a different form:
\[
\forall x_1,\ldots,x_m\in\mathbb Z\quad
p(a,x_1,\ldots,x_m)\ne0.
\]
No amount of unsuccessful finite search is, by itself, the exhaustive search
of the unbounded domain.

\subsection{DPRM and represented computation}

The Davis--Putnam--Robinson--Matiyasevich theorem identifies the expressive
strength hidden in this static problem.  Every recursively enumerable set
$W\subseteq\mathbb N$ has a Diophantine representation: there is a polynomial
$p$ such that
\[
a\in W
\quad\Longleftrightarrow\quad
\exists\vec x\;p(a,\vec x)=0
\]
(with standard harmless variations between integer and nonnegative integer
solutions) \cite{DavisPutnamRobinson1961,Matiyasevich1993}.
Take $W$ to be the halting set. Once a representing polynomial $p$ has
been fixed, substituting the input code $a$ gives the equation
$p(a,\vec x)=0$. A decision procedure for solvability would therefore
decide whether the encoded computation halts.

Here visible temporal evolution has disappeared.  The polynomial does not
move through configurations, branch through derivations, or read a program as
an interpreter.  The history of a represented computation has been absorbed
into an arithmetic existence condition.

Yet the finite-witness asymmetry remains:
\[
\begin{array}{c|c}
\text{computational form}&\text{Diophantine form}\\ \hline
\text{successful finite computation}&\text{integer solution}\\
\text{finite computational history}&\text{finite solution tuple}\\
\text{failure of every finite success}&\text{absence of all solutions}.
\end{array}
\]
This is precisely why Hilbert's tenth problem is valuable for the present
argument.  It shows that the obstruction survives even when open-ended
computation is no longer visible in the syntax of the target problem.

Hilbert's tenth problem should therefore not be presented as a third
operational model on exactly the same level as Turing machines or semi-Thue
systems.  The polynomial equation is a representation of computational
behaviour rather than an interpreter executing that behaviour step by step.

This difference is explanatory.  Turing's circle-free machine makes
productive infinity visible.  Semi-Thue systems make branching infinity
visible.  Partial recursive functions display open-ended search as
partiality.  A Diophantine equation hides the evolution and preserves only the
existence or absence of a finite witness.

The reduction carries the distinction between halting and nonhalting
into the distinction between existence and absence of an integer
solution. In Markov's example the starting point changes: the entire
truth table is already given. The question is whether a short scheme
computes it, and the proof begins by asking what a procedure deciding
that very question would enable us to construct.

\section{Markov's Direct Proof for Boolean Functions}
\label{sec:markov}

A truth table tells us the value of a Boolean function on every input.
Can we decide from the table whether the function has a short program?
Markov studied this question for normal algorithms
\cite{Markov1964,Markov1967}. We follow the proof in
\cite[Secs.~1--2]{Matiyasevich1984}.

Let $A$ be a finite alphabet. The input, each intermediate word, and
any output belong to $A^*$. A \emph{Markov normal algorithm} over $A$
is specified by a \emph{scheme}, a finite ordered list of substitution
rules. Each rule has one of the two forms
\[
  P\to Q \quad\text{(ordinary)},\qquad
  P\mathrel{\to\!\cdot} Q \quad\text{(terminal)},
\]
where $P,Q\in A^*$ may be empty. The arrow and terminal mark are
symbols of the scheme notation, outside $A$.

A rule with left-hand side $P$ applies to the current word $W$ if
$W=XPY$ for some $X,Y\in A^*$. Starting with the input word, carry out
the following step:
\begin{enumerate}
\item Read the scheme from the top and select the first applicable
rule. If none applies, halt with output $W$.
\item For the selected rule choose the leftmost occurrence of $P$,
that is, the factorization $W=XPY$ with $X$ shortest. Replace $W$ by
$XQY$. In particular, if $P$ is empty, the substitution inserts $Q$
at the beginning of $W$.
\item If the selected rule is terminal, halt with output $XQY$.
If it is ordinary, start again at the top of the scheme with $XQY$
as the current word.
\end{enumerate}
Thus the scheme and input determine a unique run. If it continues
forever, the algorithm is undefined on that input.

Fix the working alphabet $\{0,1,a,b,c\}$. Three further symbols encode
the arrow, the terminal mark, and the separator between rules. The
length of a scheme is the length of its description over these eight
symbols. An $n$-argument Boolean function is computed by a scheme if
the scheme halts with the correct bit on every word in $\{0,1\}^n$.
Its behaviour on inputs of other lengths is unrestricted. Every table
has such a scheme: for each row, use a terminal rule replacing its
$n$-bit input by its output bit.

Put $m_n=\lfloor 2^n/3\rfloor$ and call a table \emph{complex} if
no scheme of length at most $m_n$ computes its function. There are
$2^{2^n}$ tables. Since $3m_n<2^n$, the total number of strings
available for short schemes satisfies
\[
  \sum_{j=0}^{m_n}8^j < 2\cdot 8^{m_n}
     =2^{3m_n+1}\leq 2^{2^n}.
\]
At a given arity one scheme computes at most one table. Hence at every
arity there is a complex table.

The proof will describe a procedure in ordinary mathematical language
and then measure the length of its scheme. The link between these steps
is Markov's \emph{normalization principle}, presented by Matiyasevich
\cite[Sec.~1]{Matiyasevich1984} as a formulation of Church's thesis for
words. Every effective procedure transforming words over an alphabet
into words over that alphabet can be carried out by a normal algorithm
with the same input--output behaviour, allowing auxiliary letters in
its computation. The appeal to an informal notion of effective procedure
gives the principle the status of a thesis. In the proof below the
implementation required is quite specific: enumerate binary tables,
apply a given decision scheme, and look up a bit. Markov's scheme
constructions allow these operations to be combined, and auxiliary
letters can be encoded over the fixed working alphabet
\cite{Markov1967,Matiyasevich1984}. What matters for the length argument
is that this gives one scheme for all input lengths.

\begin{proposition}[Markov]
No algorithm decides, given a truth table of arbitrary arity, whether
it is complex.
\end{proposition}
\begin{proof}
Suppose $D$ decided this question. On a binary input $x$ of length $n$,
enumerate the $2^n$-bit tables in lexicographic order and use $D$ to
select the first complex table $T_n$. Read from $T_n$ the bit in the
row indexed by $x$, with the rows likewise in lexicographic order.
The count above ensures that the search terminates. All inputs of the
same length select the same table, so this procedure computes the
function of $T_n$ on every $n$-bit input.

Let $L$ be the length of the single normal scheme implementing this
procedure with $D$ as a subroutine. The scheme obtains $n$ from $x$, so
$L$ is independent of $n$. Choose $n$ with $m_n\geq L$. The selected
table $T_n$ is then computed by a scheme of length at most $m_n$,
contradicting the verdict by which it was selected.
\end{proof}

Given a truth table $T$ of arity $n$, list all normal schemes of length
at most $m_n$ and all $n$-bit inputs in lexicographic order. The observer
can simulate the resulting finite family of runs in rounds. In each
round, take each scheme in turn and advance its run on each input by
one step wherever the run is still active. Record the final word of
each run that halts. As soon as one scheme has halted on every input
$x$ with output $T(x)$, the observer can stop: the table has a short
scheme. The finitely many completed runs of that one scheme witness
agreement with the whole table.

What would allow the observer to stop and declare $T$ complex? A wrong
final word on one input eliminates a candidate scheme. But suppose a
candidate has returned the prescribed bit on every input except one,
where its run is still active. However many rounds have elapsed, that
run may yet halt with the prescribed bit. If it runs forever, it will
never produce a wrong final word either. The list of runs is finite;
what is missing is a uniform effective way to tell when the search has
continued long enough to exclude every candidate. A separate argument
can settle a particular run, but elapsed time alone supplies no such
witness.

Markov's proof takes precisely that further step. Suppose the observer
had an effective test that always delivered the verdict. The test could
then be used \emph{inside a scheme}: on each input, select the first
table it declares complex at that arity and return the prescribed bit.
The verdict would help compute the very function whose short computation
it rules out. This is what the direct proof contributes. The finite
observations explain why waiting for evidence is inconclusive; the
construction shows why no other effective way of reaching the verdict
can succeed uniformly either.

\section{Simple Numbers and the Problem of the Finite Endpoint}
\label{sec:simple}

This section is motivated by Chaitin \cite{Chaitin1966} and Radó's
Busy Beaver construction \cite{Rado1962}. We use the terminology
of Woodin \cite{Woodin}.

Consider Turing machines with tape alphabet $\{0,1\}$, $N\geq 1$
working states, and one additional halting state. Initially every
tape square contains $0$, and the machine starts in a designated
working state. Each step writes a symbol, moves one square left
or right, and enters a working state or the halting state.
Unused working states are permitted.

A positive integer $K$ is \emph{$N$-simple} if such a machine halts
with exactly one block of $K$ consecutive $1$'s, all other squares
containing $0$, and its head scanning the $0$ immediately to the
left of the block.

We adapt Markov's argument to Turing machines and give a direct proof
that no algorithm decides, given $N$ and $K$, whether $K$ is $N$-simple.

Put
\[
S_N=\{K\geq 1:K\text{ is }N\text{-simple}\}.
\]
There are $4(N+1)$ possible instructions for each of the $2N$
state-symbol pairs, so
\[
|S_N|\leq \bigl(4(N+1)\bigr)^{2N}.
\]
Thus every $S_N$ is finite and hence recursive: a membership
decider can have its complete finite list built into it.
This does not provide an algorithm for obtaining the list from $N$.

The sets $S_N$ can be enumerated uniformly by simulating all
$N$-state machines in parallel and recording their qualifying
halting outputs. Checking the output condition is effective:
only finitely many tape squares have been visited, and all
unvisited squares remain $0$.

The stopping requirement matters. A small machine can keep writing
$1$'s on fresh squares, successively producing
\[
1,\quad 11,\quad 111,\quad\ldots .
\]
It thereby produces every positive finite block length, but does
not make those lengths halting outputs under the same state bound.
Membership in $S_N$ requires the machine itself to stop in the
prescribed configuration.

The output convention is specified externally, and an observer
checks whether a halted machine satisfies it. The machine need
not count or interpret its output. An observer who instead stops
the machine upon seeing $K$ ones supplies an additional stopping
procedure and therefore changes the condition being studied.

The relation
\[
\mathrm{SIMPLE}=\{(N,K):K\in S_N\}
\]
has both the state bound and the proposed output as inputs.
The uniform relation is recursively enumerable: a machine table and a
finite halting computation with the required output witness membership.
We can prove its undecidability directly by adapting the selection
argument of Section~\ref{sec:markov} to machines started on a blank tape.

\begin{proposition}
\label{prop:uniform-simple}
No Turing machine decides, given positive integers $N$ and $K$,
whether $K$ is $N$-simple.
\end{proposition}
\begin{proof}
Suppose such a Turing machine $D$ existed. On every input pair $(N,K)$
it would halt and answer yes exactly when $K$ is $N$-simple. For each $N$, let $q(N)$
be the first positive integer for which $D(N,K)$ answers no as $K$
runs through $1,2,3,\ldots$. Such an answer must occur because only
finitely many numbers are $N$-simple. If $D$ is correct, no
$N$-state machine produces $q(N)$ in the prescribed form.

We use $D$ inside a fixed machine $B$. Give $B$ a block of $m$ ones
as input. It counts them, computes $N=2^m$, and asks $D$ in turn
about $(N,1),(N,2),(N,3),\ldots$. At the first no, $B$ has found
$q(N)$. It leaves a single block of $q(N)$ ones on the tape, erases
all other marks, and halts on the zero immediately to the left of the
block. Let $c$ be the number of working states of $B$, including
those used by $D$. The same $B$ works for every $m$.

An $N$-state machine must start on a blank tape, so it must supply
$B$ with those $m$ ones itself. Choose $m$ large enough that
$m+c\leq 2^m$, and put $N=2^m$. Begin with a chain of $m$ states, each of which writes a $1$ and moves
the head one square to the right. After writing the last $1$, the machine
enters $B$ with its head immediately to the right of the block. The whole machine uses $m+c$ working states. Add unused
states to bring the count to $N$. We now have an $N$-state machine
that starts on a blank tape and produces $q(N)$, the very number
$D$ declared was not $N$-simple.
\end{proof}

In Markov's proof the arity is available from the input. Here the
initial tape is blank, and the logarithmic state cost of supplying
$N$ is what makes the same argument work. In both cases the observer
can verify a successful finite computation. A uniform decision about
all candidates would additionally let us select an output beyond their
reach and produce it within the very bound used to select it.

Let us consider the state complexity function
\[
 C(K)=\min\{N:K\in S_N\}.
\]
Thus $C(K)$ is the least number of working states needed to produce
$K$ in the prescribed form. The minimum exists because a machine can
write any prescribed block and halt with its head in the required
position. If $C(K)\leq N$, we can give such a minimal machine exactly
$N$ working states by adding $N-C(K)$ states that it never enters.
It still produces $K$. Conversely, if $K\in S_N$, the definition of
the minimum gives $C(K)\leq N$. A machine computing $C(K)$ could
therefore decide whether $K$ is $N$-simple by comparing $C(K)$ with
$N$, contrary to Proposition~\ref{prop:uniform-simple}. Hence $C$ is not computable.
This gives the corresponding description-complexity conclusion in
the spirit of Chaitin \cite{Chaitin1966}. It also follows that no
algorithm, given $N$, returns the complete finite list $S_N$ and
halts, or constructs a membership decider for that slice.

Proposition~\ref{prop:uniform-simple} asks whether a particular $K$
occurs among the outputs in $S_N$. Consider a second question about
the same set. Suppose an observer simulates all $N$-state machines in
rounds, advancing each active machine by one step per round. Whenever
a machine halts with a qualifying output, the observer records the
largest value seen so far. At some finite round this record reaches
its final value. Can the observer recognize when that has happened?
Can we at least compute from $N$ an upper bound on how large the
record may become?

The final value is
\[
  \Sigma_S(N)=\max S_N,
\]
the counterpart of Radó's Busy Beaver productivity function for our
output convention \cite{Rado1962}. The maximum exists for every
$N\geq 1$: the set is finite, and it contains $1$ because a machine
can write one $1$, move left, and halt, with any remaining states
unused. If an effective rule could always tell the observer when
the record was final, we could compute $\Sigma_S(N)$ simply by
simulating until the rule said to stop.

Even a computable upper bound for $\Sigma_S$ would suffice to decide
halting. To see why, take any $N$-state machine $M$. From its table
construct a machine $\widehat M$ that simulates $M$ on the blank tape
and counts its steps. If $M$ halts after $t$ steps, $\widehat M$
leaves a single block of $t+1$ ones, clears its workspace, and halts
with its head immediately to the left of the block. Let $r$ be the
number of working states in $\widehat M$. We can read $r$ from its
transition table before running either machine.

Suppose a total computable function $B$ satisfied
$\Sigma_S(r)\leq B(r)$ for every $r$. If $M$ ever halts, its running
time $t$ must satisfy
\[
  t+1\leq \Sigma_S(r)\leq B(r),
\]
since $t+1$ is then a qualifying output of $\widehat M$. We could
therefore run $M$ for $B(r)$ steps and answer the halting question:
if $M$ were still running, it could never halt. This contradicts
the undecidability of blank-tape halting (any finite input can be
written onto the tape by the machine itself before simulation).
This reduction shows that $\Sigma_S$ has no total computable upper
bound.

The finite--infinite distinction of Section~\ref{sec:boundary} thus
arises even for a finite collection of machines. When the observer
first sees the largest output, its halting computation already
witnesses that this value is attainable. What would justify calling
it the largest is a further fact about the machines still running:
none will ever halt with a larger qualifying output. For each fixed
$N$ there is a round by which the final record has been reached.
There is no effective procedure that tells the observer, for every
$N$, when the record can be declared final.

\section{A Direct Proof for Blank-Tape Nonhalting}
\label{sec:direct-nonhalting}

Consider once more the finite family of $N$-state machines of
Section~\ref{sec:simple}, each started on a blank tape. This time
we record how many steps each halting machine takes, regardless of
what it leaves on its tape. There is a longest halting run: the
family is finite and contains a machine that halts on its first step.
Write $t(N)$ for the length of this longest run.

\begin{proposition}\label{prop:blank-nonhalting}
No Turing machine decides, given the description of a Turing machine,
whether it runs forever on a blank tape.
\end{proposition}
\begin{proof}
Suppose such a machine $D$ existed. Given $N$, list all $N$-state
machines and use $D$ to set aside those that run forever. Simulate
each remaining machine until it halts, counting its steps. When the
last simulation finishes, the largest count is $t(N)$. This gives
a single procedure for computing $t(N)$ from $N$.

As in Proposition~\ref{prop:uniform-simple}, take $N=2^m$. On input
a block of $m$ ones, a fixed machine $B$ computes $N$ and then
$t(N)$ by the procedure just described. It now takes at least $t(N)+1$
further steps and halts. For example, it can count down from $t(N)+1$
to zero, taking at least one step for each decrement.

Let $c$ be the number of working states of $B$, including the test
$D$. Choose $m$ large enough that $m+c\leq 2^m=N$. Starting on a
blank tape, a chain of $m$ states writes the input block for $B$ and
passes control to it. Add unused states to bring the count to $N$.
This machine halts, so its running time is among those used to define
$t(N)$. Yet its countdown alone takes more than $t(N)$ steps.
\end{proof}

Section~\ref{sec:boundary} expressed nonhalting arithmetically: for
every $s$, the machine is still running after $s$ steps.
Proposition~\ref{prop:blank-nonhalting} gives this observation a
converse use. If $t(N)$ were known, a single finite test would suffice
for any $N$-state machine started on a blank tape: a machine still
running after $t(N)$ steps runs forever. A nonhalting decider would
supply precisely this bound, and the construction following Markov's
idea would produce an $N$-state machine that halts beyond it. In this
sense the diagonal argument takes numerical form: the machine belongs
to the very class whose halting times it is constructed to exceed.

For the observer, that information has a precise meaning. Every halt
is visible when it occurs. To recognize the \emph{last} halt in the
family, the observer must also account for the machines still running.
The assumed test would do exactly that, for every $N$. The contradiction
shows why such a verdict cannot be obtained uniformly. As in
Section~\ref{sec:boundary}, the stronger conclusion about finite
witnesses follows: blank-tape halting is recognizable by simulation,
so a recognizer for nonhalting as well would decide the question by
running the two recognizers in parallel.

\section{Conclusion: Finitude, Observation, and Undecidability}
\label{sec:conclusion}

A halting configuration, a derivation reaching a designated word, and
an integer tuple satisfying an equation each give a finite witness.
What the witness establishes depends on the question. One branch
suffices for existential acceptance in a semi-Thue system. For
Turing's circle-free machines, each new output figure meets one more
demand, and the question is whether every finite demand will be met.
Particular machines may admit finite proofs of continued production.
The problem of deciding this for an arbitrary machine remains.

Almog's question about genuine finitude has a computational counterpart
here. Every standard finite run can be checked step by step. A
first-order model of arithmetic may nevertheless contain a nonstandard
number that it regards as the length of a halting computation.
Thus even when the rule for checking a witness is fixed, it matters
over which numbers the assertion of its existence is interpreted.

A reduction can explain how finite evidence survives a change of
representation. In the Diophantine representation of halting, an
integer solution witnesses in arithmetic what a terminating run
witnesses in the machine. An internal proof brings a different feature
into view. In a semi-Thue system, for example, words can describe
rewriting systems, so that rewriting itself can interpret a description
and carry out the diagonal construction.

Markov's proof begins where one might expect the observer's task to
be easiest. The entire truth table is given, and the short schemes
can all be listed. If an observer could decide which tables those
schemes fail to compute, that very test could be incorporated into a
short scheme computing one of the tables it selects. The same idea
applies to $N$-simple numbers: a test for membership in $S_N$ would
enable a machine within the state bound to produce the first positive
integer the test excludes.

This brings us back to halting. In Section~\ref{sec:turing} a machine
receives its own description and acts against the predicted verdict.
In Section~\ref{sec:direct-nonhalting} a proposed verdict on nonhalting
would let an observer identify the last halt among finitely many
machines. From those verdicts one could compute the longest halting
time and build a machine in the same family that outlasts it and
halts. The two proofs meet at the point where a verdict available to
the observer becomes an instruction available to a machine. Each halt
has a finite witness. What cannot be supplied uniformly is the
assurance that the halt just witnessed is the last.

\section*{Acknowledgements}

The author thanks Joseph Almog for discussions concerning finitude,
first-order expressibility, and the relation between incompleteness and the
standard finite. He thanks Hugh Woodin for introducing him to the notion of an
$N$-simple number and Yuri Matiyasevich for guiding him to Markov's direct
proof of undecidability. The author used ChatGPT (OpenAI) during the preparation of this manuscript for editorial assistance, including discussion of the organization of the exposition, compression and rewriting of passages, and clarification of some examples and formulations. The mathematical arguments, interpretations, and final text were reviewed and are the responsibility of the author.

\bibliographystyle{abbrvnat}
\bibliography{references_undec}

@unpublished{Almog2026,
  author = {Almog, Joseph},
  title = {Incompleteness in Rerum Natura, Completeness Engineered: Archaic Truth, Semantic Deformation, Model Validity},
  note = {Manuscript},
  year = {2026}
}

@book{BoolosBurgessJeffrey2007,
  author = {Boolos, George S. and Burgess, John P. and Jeffrey, Richard C.},
  title = {Computability and Logic},
  edition = {Fifth},
  publisher = {Cambridge University Press},
  address = {Cambridge},
  year = {2007},
  doi = {10.1017/CBO9780511804076}
}

@article{Chaitin1966,
  author = {Chaitin, Gregory J.},
  title = {On the length of programs for computing finite binary sequences},
  journal = {Journal of the ACM},
  volume = {13},
  number = {4},
  pages = {547--569},
  year = {1966},
  doi = {10.1145/321356.321363}
}

@article{DavisPutnamRobinson1961,
  author = {Davis, Martin and Putnam, Hilary and Robinson, Julia},
  title = {The decision problem for exponential {Diophantine} equations},
  journal = {Annals of Mathematics},
  volume = {74},
  number = {3},
  pages = {425--436},
  year = {1961},
  doi = {10.2307/1970289}
}

@article{HalavaMatiyasevichNiskanen2017,
  author = {Halava, Vesa and Matiyasevich, Yuri and Niskanen, Reino},
  title = {Small {Semi-Thue} system universal with respect to the termination problem},
  journal = {Fundamenta Informaticae},
  volume = {154},
  number = {1--4},
  pages = {177--184},
  year = {2017},
  doi = {10.3233/FI-2017-1559}
}

@misc{HalavaNiskanenDiagonalization,
  author = {Halava, Vesa and Niskanen, Reino},
  title = {Diagonalization and undecidability in {Semi-Thue} systems},
  howpublished = {arXiv:2610.40105 [cs.CC]},
  year = {2026},
  eprint = {2610.40105},
  archivePrefix = {arXiv},
  primaryClass = {cs.CC},
  doi = {10.48550/arXiv.2610.40105},
  url = {https://arxiv.org/abs/2610.40105},
  note = {\doi{10.48550/arXiv.2610.40105}}
}

@book{Matiyasevich1993,
  author = {Matiyasevich, Yuri},
  title = {{Hilbert}'s Tenth Problem},
  publisher = {MIT Press},
  address = {Cambridge, MA},
  series = {Foundations of Computing},
  year = {1993},
  isbn = {9780262132954},
  url = {https://mitpress.mit.edu/9780262132954/hilberts-10th-problem/}
}

@article{Post1944,
  author = {Post, Emil L.},
  title = {Recursively enumerable sets of positive integers and their decision problems},
  journal = {Bulletin of the American Mathematical Society},
  volume = {50},
  number = {5},
  pages = {284--316},
  year = {1944},
  doi = {10.1090/S0002-9904-1944-08111-1}
}

@article{Rado1962,
  author = {Rad{\'o}, Tibor},
  title = {On non-computable functions},
  journal = {Bell System Technical Journal},
  volume = {41},
  number = {3},
  pages = {877--884},
  year = {1962},
  doi = {10.1002/j.1538-7305.1962.tb00480.x}
}

@article{Turing1936,
  author = {Turing, Alan M.},
  title = {On computable numbers, with an application to the {Entscheidungsproblem}},
  journal = {Proceedings of the London Mathematical Society},
  volume = {s2-42},
  number = {1},
  pages = {230--265},
  year = {1936},
  doi = {10.1112/plms/s2-42.1.230}
}

@article{Turing1939,
  author = {Turing, Alan M.},
  title = {Systems of logic based on ordinals},
  journal = {Proceedings of the London Mathematical Society},
  volume = {s2-45},
  number = {1},
  pages = {161--228},
  year = {1939},
  doi = {10.1112/plms/s2-45.1.161}
}

@misc{Woodin,
  author = {Woodin, W. Hugh},
  howpublished = {Personal communication},
  year = {2026}
}

@article{Matiyasevich1984,
  author = {Matiyasevich, Yu. V.},
  title = {Studies in certain algorithmic problems of algebra and number theory},
  journal = {Trudy Mat. Inst. Steklov.},
  volume = {168},
  pages = {218--235},
  year = {1984},
  note = {English translation in Proc. Steklov Inst. Math. 168 (1986), 227--252},
  url = {https://www.mathnet.ru/eng/tm2230}
}

@article{Markov1964,
  author = {Markov, A. A.},
  title = {Normal algorithms which compute {Boolean} functions},
  journal = {Dokl. Akad. Nauk SSSR},
  volume = {157},
  number = {2},
  pages = {262--264},
  year = {1964},
  url = {https://www.mathnet.ru/eng/dan29821}
}

@article{Markov1967,
  author = {Markov, A. A.},
  title = {Normal algorithms connected with the computation of {Boolean} functions},
  journal = {Math. USSR-Izv.},
  volume = {1},
  number = {1},
  pages = {151--194},
  year = {1967},
  doi = {10.1070/IM1967v001n01ABEH000552},
  note = {Russian original in Izv. Akad. Nauk SSSR Ser. Mat. 31 (1967), 161--208}
}

\end{document}